\documentclass[twocolumn,twocolappendix]{openjournal}
\usepackage{natbib}
\usepackage{graphicx,amsmath,amssymb,amstext}
\usepackage{amsbsy,amsfonts,amsthm,color}
\usepackage[colorlinks,linkcolor=blue,citecolor=blue,urlcolor=blue ]{hyperref}
\usepackage[utf8]{inputenc}
\usepackage{float}
\usepackage[caption=false]{subfig}
\usepackage{upgreek}
\usepackage{lipsum}

\usepackage[usenames,dvipsnames]{xcolor}
\usepackage[normalem]{ulem} 
\usepackage{array}
\usepackage{booktabs} 
\usepackage{multirow}
\usepackage{orcidlink}

\newcommand{\synthesizer}{\mbox{\tt Synthesizer}}

\newcommand{\eazy}{\mbox{\tt{EaZy-py}}}
\newcommand{\bdfinder}{\mbox{\tt{BD-Finder}}}

\newcommand{\jwst}{\mbox{\emph{JWST}}}
\newcommand{\hst}{\mbox{\emph{HST}}}
\newcommand{\nroman}{\mbox{\emph{Roman}}}
\newcommand{\euclid}{\mbox{\emph{Euclid}}}
\newcommand{\wfi}{\mbox{\sc wfi}}
\newcommand{\abell}{\mbox{Abell~3128}}

\newcommand{\crest}{\mbox{\tt CREST}}

\newcommand{\cosmosweb}{\mbox{\sc cosmos-web}}
\newcommand{\hlwas}{\mbox{\sc hlwas}}
\newcommand{\rxdf}{\mbox{\sc rxdf}}

\newcommand{\cosmos}{\mbox{\sc cosmos}}

\newcommand{\lya}{Ly$\alpha$}

\newcolumntype{C}[1]{>{\centering\arraybackslash}p{#1}}

\newcommand\blfootnote[1]{%
  \begingroup
  \renewcommand\thefootnote{}\footnote{#1}%
  \addtocounter{footnote}{-1}%
  \endgroup
}

\renewcommand{\farcs}{.\!\!^{\prime\prime}}

\usepackage{textcase}

\begin{document}

\title{Has Roman Broken the Universe? \\ First Photometric Candidates and Extreme Value Statistics at ${\lowercase{Z}}>6$}.

\author{Jack C. Turner$^{1, 2\, \star \, \orcidlink{0000-0001-6247-041X}}$}
\blfootnote{$^{\star}$\mbox{Corresponding author, email: \href{mailto:jack.turner@manchester.ac.uk}{jack.turner@manchester.ac.uk}}}
\author{Duncan Austin$^{1 \,\orcidlink{0000-0003-0519-9445}}$}
\author{Christopher J. Conselice$^{1 \,\orcidlink{0000-0003-1949-7638}}$}
\author{Jordan C. J. D'Silva$^{1 \,\orcidlink{0000-0002-9816-1931}}$}
\author{\mbox{Carys J. E. Gilbert}$^{1 \,\orcidlink{0009-0001-4012-3043}}$}
\author{Louis Quilley$^{1 \,\orcidlink{0009-0008-8375-8605}}$}

\affiliation{$^1$Jodrell Bank Centre for Astrophysics, University of Manchester, Oxford Road, Manchester M13 9PL, UK}
\affiliation{$^2$Astronomy Centre, University of Sussex, Falmer, Brighton BN1 9QH, UK}

\begin{abstract}

We leverage the deep multi-wavelength dataset produced by commissioning of the Nancy Grace \nroman\ Space Telescope to characterise its ability to identify intrinsically bright galaxies in the epoch of reionisation. Focusing on the \abell\ field, we identify 52 robust candidates at $6.0<z<10.5$ across $1450 \ \mathrm{arcmin}^{2}$ of Wide Field Instrument observations. A further six F158 dropout candidates are identified at $z\sim13$, implying luminosities $M_{\mathrm{UV}} < -22.5$, but a large fraction are likely to be artefacts. We use extreme value statistics (EVS) to test whether these galaxies exceed the fluxes expected within the current cosmological model. While the $6.0<z<10.5$ candidates are fully consistent with the EVS predictions, the higher-redshift sample is in $>3\sigma$ tension. Although this initially appears at odds with $\Lambda\mathrm{CDM}$, we find that adjusting the forward modelling to account for possible bursty star formation at these redshifts fully resolves the tension. Under this scenario, we expect the \hlwas\ deep tier to detect at least one $z\sim15$ galaxy. These results highlight the potential for \nroman\ to produce statistically significant constraints on the earliest stages of galaxy evolution, and we provide details of our high-redshift candidates for spectroscopic follow-up with \jwst/NIRSpec.

\end{abstract}

\maketitle



\section{Introduction}\label{sec:intro}

Since the start of deep observations with instruments onboard the Hubble Space Telescope (\hst) and the Keck Observatory, one of the primary goals of extragalactic astronomy has been pushing back the frontier of our knowledge to the first galaxies \citep{Madau_1996, Bunker_2004, Finkelstein_2013, Oesch_2016}. Since the launch of \jwst, its Near-Infrared Camera \citep{Rieke_2023_NC} has produced deep ($m_{\rm AB}\sim28-31$) photometric imaging across $\sim0.6-5\,\rm \mu m$ at spatial resolution unmatched by previous instruments \citep{Bagley_2024, Eisenstein_2026}. These observations extend the comprehensive UV-optical coverage of the \hst\ Advanced Camera for Surveys \citep{Ford_2003} to redder wavelengths, and complement that of the Wide Field Camera 3 Infrared channel \citep{Kimble_2008}. Together, this broad wavelength coverage has facilitated robust constraints on the Lyman breaks and rest-frame UV emission of galaxies at $z>10$ \citep{Finkelstein_2022b, Adams_2023, Austin_2023, Donnan_2023}. With \jwst/NIRSpec \citep{Jakobsen_2022}, the current redshift frontier has been spectroscopically confirmed at $z=14.44\pm0.02$ \citep{Naidu_2026}, only $300 \ \mathrm{Myr}$ after the Big Bang. 

The sources in this high-redshift regime provide a unique window into the most uncertain aspects of our current understanding of galaxy formation and evolution. For example, the UV-luminosity function at $z>10$ has been found to be in significant tension with pre-\jwst\ models \citep{Adams_2024, Finkelstein_2024, Harikane_2024, McLeod_2024, conselice2025}. Proposed explanations include bursty star formation scenarios in which galaxies may temporarily exceed expected luminosities \citep{Sun_2023, Gelli_2024, Bregou2026}, or high-efficiency scenarios that proceed without stellar feedback \citep{Li_2024}. The stellar populations may also differ fundamentally from those at low redshift, comprising Population-III systems formed with a top-heavy initial mass function \citep{Inayoshi_2022, Yung_2024}. Furthermore, the number densities of massive black holes \citep{Maiolino_2024, Habouzit_2025} and quiescent galaxies \citep{Weibel_2025, Baker_2025} in the early universe have also been found to exceed simulation predictions. Post-\jwst\ models now invoke rapid super-Eddington accretion \citep{Chaikin_2026, Schaye_2026} and intense stellar and AGN feedback to recover observed relations \citep{Dome_2024, Kimmig_2025}.

While NIRCam's sensitivity is unparalleled, its field of view (FOV) spans only $\sim9.8 \ \mathrm{arcmin}^{2}$. \cosmosweb, the largest-area \jwst\ survey, observed $\sim0.54 \ \mathrm{deg}^{2}$ in five filters over 255 hours \citep{Casey_2023}. Even ensemble studies that collate imaging collected over several cycles do not exceed $2\ \mathrm{deg}^{2}$ \citep{Austin_2026, McLeod_2026, flagsi}. It is therefore challenging to constrain the bright end of the UV-luminosity function with statistical significance. While a number of bright $M_{\rm UV}\lesssim-20$ sources have been identified spectroscopically \citep{Castellano_2024, Ferrara_2024}, most notably GN-z11 at $M_{\rm UV}\simeq-21.5$ at $z=10.6034\pm0.0013$ \citep{Oesch_2016, Bunker_2023}, we are yet to probe the abundance of these systems across the wide sky areas where cosmic variance becomes insignificant.

Next-generation telescopes such as \euclid\ \citep{Euclid-Collaboration_2025} are beginning to explore this regime across thousands of square degrees. Harnessing a $0.5 \ \mathrm{deg}^{2}$ FOV, \euclid's Quick Data Release \citep[Q1;][]{EuclidQ1} covering $63.1\,\rm deg^2$ has already yielded the first ultra-luminous ($M_{\rm UV}<-23.5$) $z>6$ candidates \citep{EuclidAllen2026}. The first full data release (DR1) now spans $\sim1900\,\rm deg^2$ \citep{EuclidDR1}, but comes at the cost of depth and spatial resolution relative to \jwst.  

The Nancy Grace \nroman\ Space Telescope  \citep{Perkins_2024} is positioned between these sensitive and wide-area regimes, making it the ideal observatory with which to study the early universe with statistical significance. The \nroman\ Wide Field Instrument \citep[\wfi;][]{Schlieder_2024} is equipped with eight broadband photometric filters spanning $\sim0.4-2.4 \ \mathrm{\mu m}$, which achieve $10\sigma$ depths of $\sim25.5-27.5$ in only $10 \ \mathrm{ks}$ integration time. Each pointing captures $\sim 0.28 \ \mathrm{deg}^{2}$, a factor of $100$ increase over \jwst/NIRCam. \nroman\ commissioning has already produced an abundant dataset comprising views of the Galactic Centre (P1054), the nearby Large Magellanic Cloud (P1006, P1018), and well-established extragalactic fields such as \cosmos\ (P1049). These observations span the full wavelength range of the \wfi\ in order to fully characterise its photometric capabilities, alongside its prism and grism spectroscopic modes.

This commissioning data can be used to begin exploring \nroman's ability to identify luminous galaxies in the early universe. With at most eight broadband filters, and many commissioning datasets and planned surveys observing in fewer, photometric redshift confidence is highly sensitive to the exact position of the Lyman break. This results in a complex selection function when applying criteria to remove poorly constrained objects, which could introduce bias in measured UV luminosity functions.

In this work, we use extreme value statistics \citep[EVS;][]{Gumbel_1958} as an alternative way to probe the first high-redshift luminous galaxies identified by \nroman. In general, EVS predicts the single most extreme object expected in a dataset under an assumed model. Rather than relying on precise constraints on an entire population, a single object exceeding this prediction can be considered evidence against the model. In astronomy, these extreme objects are often the easiest to observe. EVS has already been applied to galaxy clusters \citep{Davis_2011, Holz_2012}, and to the most massive \citep{Boylan-Kolchin_2023, Lovell_2023, Jespersen_2025} and most intrinsically luminous \citep{Heather_2024} galaxies identified by \jwst. \citet{Lovell_2026} present an alternative approach, forward modelling the observer-frame fluxes of the most extreme galaxies so that predictions can be compared directly with the observed photometry. This avoids inferring physical properties through SED fitting, which at high redshift is subject to biases from outshining and strong nebular emission \citep{Endsley_2023, Harvey_2025_b}. This is particularly valuable for \nroman, which only probes the rest-frame UV of galaxies at $z\gtrsim8$ with broad filters.

In Section \ref{sec:data} we describe the processing of a particularly rich \nroman\ commissioning dataset, and our approach to de-lensing. In Section \ref{sec:dropouts} we use this data to identify bright galaxy candidates in the epoch of reionisation, and report their positions and basic properties. In Section \ref{sec:evs} we investigate whether these candidates are consistent with EVS predictions. 
\section{Roman Data}\label{sec:data}

The galaxy cluster \abell\ was observed on 26-27 October 2026 as part of Programme 1061 (PI: J.~Schlieder), entirely after final focusing and after fine guiding was enabled. The observations, centred on $(\mathrm{RA}, \mathrm{DEC}) = (52.68^\circ, -52.53^\circ)$, comprise imaging in F062, F106, F146, F158 and F213, in addition to grism spectroscopy, for a total exposure time of $6.4 \ \mathrm{hours}$. Each imaging filter was observed in a single visit at a common pointing and position angle, with 36 exposures in F062 and 18 in each of the other filters. The combination of broad wavelength coverage and exceptional depth at the shortest wavelength makes this field among the best commissioning datasets for revealing high-redshift galaxy candidates. As each filter was completed in one visit, the publicly available ``L3'' mosaics of each skycell already have the maximum available depth. We therefore adopt these mosaics, spanning 238 skycells at $55 \ \mathrm{mas}$ resolution, for our analysis after additional processing to make them science-ready.

\subsection{Image Processing}\label{data:processing}

We start by converting the files provided in \texttt{.asdf} format to \texttt{.fits}, which standard tools accept more readily. This includes the Consistent Reduction Extraction and SED fitting Tools (\crest\footnote{\href{https://github.com/jackcturner/crest}{github.com/jackcturner/crest}}) Python pipeline, which homogenises the use of these tools and is adopted for the processing described herein. We preserve only the science, weight and error extensions, which are sufficient for our analysis.

\subsubsection{Background Subtraction}\label{data:background}

We estimate the remaining sky background by applying the tiered source-masking approach of \citet{Bagley_2023} consistently to each skycell. First, an image is prepared for tiered masking by removing large-scale fluctuations. We estimate rough local background values by filtering over sets of $3\times3$ $\sim \mathrm{9 \ arcsec}^{2}$ boxes and replace any peak detected at $>5\sigma$ with this value. This image is then median filtered with a ring of width $\sim0\farcs16$ and inner radius $2\farcs5$ to produce an image with a background that is flat on large scales. This allows a fixed detection threshold to be used across an entire skycell, regardless of its native weight variations.

The tiered process begins by further smoothing the ring-median-filtered image with a Gaussian kernel with a width of 15 pixels and masking sources with 10 connected pixels detected at $>2\sigma$ significance. Each source mask is then dilated by a circular footprint with $r=15 \ \mathrm{pixels}$. We compute a new global background after excluding these pixels, then replace them with the same global value. Three more tiers of iterative masking proceed, with the Gaussian kernel width $\{10, 5, 3\}$, minimum connected pixels $\{10, 5, 3\}$ and dilation radius $\{12, 8, 6\}$ decreasing to target increasingly faint sources. \cite{flagsi} scale the $2\sigma$ detection threshold based on relative pixel weights, but we find that this is not required given the relatively uniform depth within each skycell. We merge the masks constructed from each of the five filter mosaics associated with a given skycell to account for flux that may fall marginally below the detection threshold in the lower-sensitivity long-wavelength filters. This merged mask is applied before measuring the final background from the original mosaics, now measured in higher-resolution $\sim0.63 \ {\rm arcsec}^{2}$ boxes and filtered over $5\times5$ sets.

\begin{figure}
    \centering
    \includegraphics[width=\columnwidth]{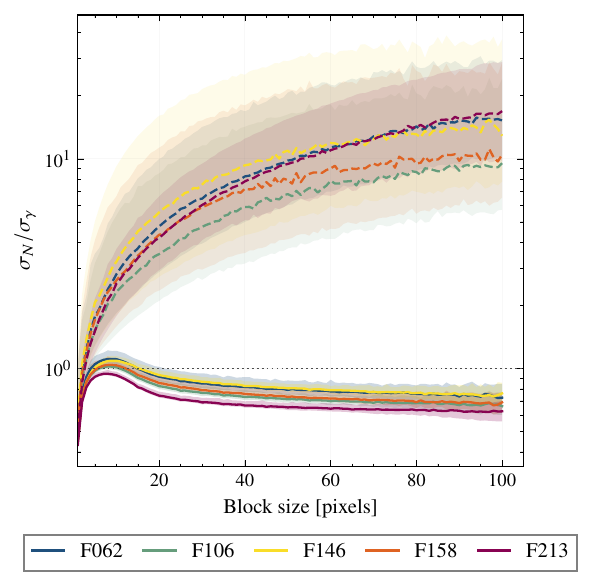}
    \caption{Comparison of the background RMS in the L3 science images before (dashed) and after (solid) background subtraction, normalised by the minimum expected from photon-counting noise. Shaded regions show the 16th-84th percentile range across skycells, with the lines showing the median.}
    \label{fig:bkg}
\end{figure}

Figure \ref{fig:bkg} demonstrates the effectiveness of this approach across all skycells with at least $50\%$ science coverage. Using the source mask merged across all five filters, we identify blank regions of each skycell and rebin them in blocks of increasing side length $N$ pixels. At each scale, we compute the standard deviation across all blocks identified in each skycell and rescale it to a per-pixel value to quantify background variation at that scale, $\sigma_{N}$. Figure \ref{fig:bkg} shows how this RMS relates to a minimum expected from photon-counting noise, $\sigma_{\gamma}$, taken roughly as the mean of the error map. The lines and shaded regions show the median and 16th-84th percentile ranges across all considered skycells. The background subtraction not only reduces the RMS by up to $1 \ \mathrm{dex}$, but also significantly reduces variations between them. This facilitates a consistent analysis across large scales. The low RMS on the smallest scales represents the artificial inter-pixel correlations introduced by drizzling. Being below the ``ideal'' on large scales is not a concern, as $\sigma_{\gamma}$ is only a rough approximation, but it does demonstrate that the background subtraction is working exceptionally well.

\subsubsection{Point-Spread Functions}\label{data:psfs}

The PSF of the \wfi\ varies naturally between filters, with spatial resolution decreasing as a function of wavelength. To recover the accurate colours essential for robust photometric redshift estimates, the imaging must be homogenised to a common resolution. This requires a PSF model, which can be generated by \texttt{stpsf} \citep{Perrin_2014}. However, the PSF also varies across the \wfi\ field-of-view, so the use of a single simulated PSF may introduce inaccuracies that depend on skycell position. To minimise this effect, we measure empirical PSFs for each skycell using point sources found within it, supplemented by its closest neighbours if required.

Star identification broadly follows the approach of \cite{Skelton_2014} and \cite{Whitaker_2019}, as implemented in the \texttt{Aperpy} \citep{Weaver_2024} code. We begin by identifying peaks in each skycell, defined as regions where the flux is $10\sigma$ above its global median absolute deviation. This selects a range of objects, including artefacts and extended objects from which stars must be separated. Stars are assumed to occupy a particular locus determined by the PSF width, in the size-magnitude plane, where size, $S$, is the ratio of fluxes in $0\farcs16$ and $0\farcs32$ diameter apertures. While this locus likely contains a large, complete sample of stars, it is still impure. We address this by constructing a histogram across $1.1<S<1.9$, selecting all sources falling within 10\% of the modal size, and then fitting a linear function to these objects in the size-magnitude plane. The objects are then twice sigma-clipped at the $2.8\sigma$ level. The remaining objects are extracted in square stamps of width $3\farcs0$, and recentred based on the centre of mass determined from image moments. Objects requiring a shift of $>2$ pixels are removed. We also ensure stars are well detected and unsaturated by requiring $S/N>1000$ and $16<m_{\mathrm{AB}}<25$. 

All surviving star candidates are added to a catalogue after removing duplicates in skycell overlap regions. If a skycell contains at least $20$ stars, all are used to create a stacked PSF. Their cutouts undergo two iterations of pixel-wise $3\sigma$-clipping, with clipped pixels and those adjacent masked. Individual cutouts are discarded if $>50\%$ of the central 4-pixel radius is masked, or $>75\%$ overall. Only the final remaining cutouts are used to create the stacked PSF for that skycell. If fewer than $20$ stars are available, we collate the closest candidates from surrounding skycells until that threshold is reached, then perform the same stacking process.

\begin{figure}
    \centering
    \includegraphics[width=\columnwidth]{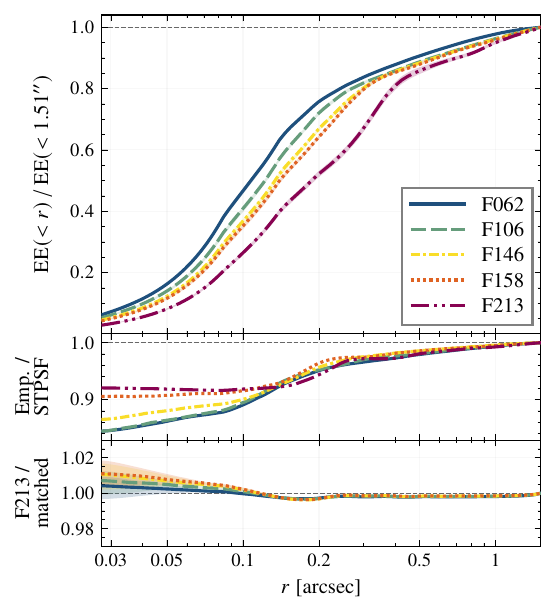}
    \caption{\emph{Top}: The curves of growth (COG) of the empirical PSFs measured for each filter, normalised by the total enclosed energy. Lines and the shaded region indicate the median and 16th-84th percentiles across all skycells where the PSF is built solely from stars within it, respectively.
    \emph{Middle}: The ratio of the median empirical enclosed energy at each radius to the \texttt{stpsf} model prediction constructed at the same pixel scale. \emph{Bottom}: The ratio between native F213 COGs and those recovered after applying matching kernels to the shorter-wavelength PSFs. The lines and shaded regions again show the median and 16th-84th percentiles across skycells, respectively. \vspace{0.25em}}
    \label{fig:psfs}
\end{figure}

The coloured lines in the top panel of Figure \ref{fig:psfs} show the median curve of growth (COG) of the empirical PSFs measured across all skycells with at least $20$ reliable stars. These behave as expected, with the shortest-wavelength F062 filter having the narrowest full width at half maximum $\mathrm{FWHM}=0\farcs152^{+0.004}_{-0.002}$, and F213 having the worst spatial resolution with $\mathrm{FWHM}=0\farcs203^{+0.003}_{-0.002}$. The barely visible shaded region shows the 16th-84th percentile range, indicating that there is very little variation across skycells. While using skycell-specific PSFs is perhaps the most accurate approach, and is what we adopt in this work, these results justify the use of field-averaged PSFs in the future. The middle panel of Figure \ref{fig:psfs} shows the ratio between the median empirical COG and that predicted by \texttt{stpsf}. There is a clear offset between the two, with the empirical PSFs less centrally concentrated by $10-15\%$, with short-wavelength filters preferentially affected. The largely flat ratio, particularly in the longer-wavelength filters, implies that the shape of the core is well reproduced by the models, consistent with their similar FWHMs, and that the discrepancy lies in additional extended light not captured by \texttt{stpsf}. These results highlight the importance of using empirical PSFs, rather than relying on pre-flight models.

We use \texttt{pypher} \citep{Boucaud_2016} to generate kernels which match each set of PSFs to that of F213, assuming a regularisation parameter $r_{r}=10^{-4}$. The ratios between the native COG of F213 and the matched shorter-wavelength filters are shown in the bottom panel of Figure \ref{fig:psfs}. This demonstrates deviations of $<2\%$, with no obvious oscillations as a function of radius. We apply the same matching kernels to each science and error image with a fast Fourier transform, and expect the same level of precision.

\subsubsection{Depths}\label{data:depths}

The point-source depth of each skycell is estimated by randomly placing up to 10000 non-overlapping $0\farcs32$ diameter apertures across areas left unmasked by the background subtraction procedure. After computing the median absolute deviation of the fluxes within the apertures and scaling by the fraction of the PSF enclosed, we recover the $5\sigma$ point-source depth in each filter for each skycell. The F062 filter is the deepest at $28.3 \ \mathrm{mag}$, allowing us to confirm Lyman dropouts at $z>5.5$ with high significance. F106, F146 and F158 have intermediate depths of 27.5, 27.9 and $27.3 \ \mathrm{mag}$ respectively, while F213 is $>1 \ \mathrm{mag}$ shallower at $25.9 \ \mathrm{mag}$. While this makes it difficult to select a representative sample of high-redshift galaxies, the brightest galaxies of interest to EVS will still be accessible.

\subsection{Photometric Cataloguing}\label{data:cataloguing}

We identify galaxies from inverse-variance-weighted stacks of F146, F158 and F213. The native resolution image is used for each filter to better preserve correlated noise, and we omit the Poisson component of the variance so as not to artificially decrease S/N in well-detected pixels. The resulting science and error images are provided to \texttt{Source~Extractor~v2.28.0} \citep{Bertin_1996} for detection. Galaxies are detected if at least 8 connected pixels exceed a significance of $\geq 1.8\sigma$, after convolving the image with a $5\times5$ Gaussian kernel of width $2 \ \mathrm{pixels}$. The key \texttt{Source~Extractor} parameters are summarised in Table \ref{tab:params}.

Forced photometry is performed on the PSF-matched images at the positions of detected sources using circular apertures with $0.16, 0.32, 0.64, 1.28 \ \mathrm{arcsec}$ diameters, and in Kron \citep{Kron_1980} apertures scaled by a factor of $2.5$. While small apertures will inherently miss some fraction of the total flux, they are expected to preserve more accurate colours than Kron apertures. We therefore adopt the $0\farcs32$ apertures for our fiducial colours, and scale them to total fluxes using the ratio of Kron to aperture flux measured in the deep F158 filter. 

We measure empirical uncertainties on all fluxes using the approach of \citet{Papovich_2016} and \citet{Finkelstein_2022}. Following forced photometry on each image, we find up to 3000 positions where an $r=25 \ \mathrm{pixels}$ aperture can be placed without overlapping the segmentation map, and up to 500 where $r=50 \ \mathrm{pixels}$ apertures can be placed. We then measure the fluxes at each of the first 3000 positions in 10 apertures with radii linearly spaced between 1 and 25 pixels, and at the other 500 positions in 10 apertures with radii between 25 and 50 pixels. Computing the median absolute deviation across each aperture size produces a relationship between noise $\sigma_{N}$ and aperture area in pixels $N$. We use \texttt{emcee} \citep{Foreman-Mackey_2013} to fit this relationship with the 2-parameter function 

\begin{equation*}
    \sigma_{N} = \sigma_{1}\alpha N^{\beta} \, ,
\end{equation*}

\noindent where $\sigma_{1}$ is the sigma-clipped standard deviation of all non-object pixels. We find that this 2-parameter model is more reliably constrained than the 4-parameter model adopted by more recent \jwst\ studies \citep{Finkelstein_2024}. To ensure the error reflects the local noise level, we scale the fit-extracted values by the ratio of the error map value at the source's centre to the overall median.

Full five-filter coverage is available in all but two of the 238 available skycells, and two more have too little area to contain even a single source. This leaves 234 skycell catalogues which we merge into a single catalogue for the entire field. Where skycells overlap, we identify duplicate sources within a $0\farcs2$ tolerance and keep the one closest to its skycell's centre.

\renewcommand{\arraystretch}{1.2}
\begin{table}
\centering
\begin{tabular}{cc}
\toprule
\textbf{Parameter} & \textbf{Value}\\

\midrule

BACK\_VALUE & 0.0\\
BACK\_SIZE & 64\\
BACKPHOTO\_TYPE & LOCAL\\
BACKPHOTO\_THICK & 16\\

\midrule

WEIGHT\_TYPE & MAP\_RMS, MAP\_RMS\\
DETECT\_THRESH & 1.8\\
DETECT\_MINAREA & 8\\
FILTER\_NAME & gauss\_2.0\_5x5\\
DEBLEND\_MINCONT & 0.005\\
DEBLEND\_NTHRESH & 32\\
CLEAN & Y\\
CLEAN\_PARAM & 5.0\\

\midrule

PHOT\_AUTOPARAMS & 2.5, 3.5\\
MASK\_TYPE & BLANK\\

\bottomrule
\end{tabular}

\caption{The key \texttt{Source Extractor} parameter values used to generate the galaxy catalogues.}
\label{tab:params}

\end{table}

\subsection{Lensing Map}\label{data:lensing}

\abell\ is a nearby ($z=0.058$), highly substructured cluster, and the focus of these first commissioning observations. As a consequence of this proximity, it is not a particularly effective lens, but its large angular extent means it magnifies a substantial fraction of the field at a low level. This inflates observed fluxes, but also reduces the effective source-plane area surveyed at high redshift, both of which are key inputs to EVS. As no lens model or magnification map is available for the full field at the time of writing, we construct our own. \citet{Werner_2007} showed that the north-eastern X-ray peak of \abell\ is dominated by a more distant cluster at $z=0.44$, later detected through the Sunyaev-Zel'dovich (SZ) effect as ACT-CL~J0330$-$5227 \citep{Hincks_2010}. This distance makes it a far more effective lens than \abell, and it is essential to include it in the lensing map. Its brightest cluster galaxy (BCG) hosts a gravitational arc \citep{Werner_2007}, spectroscopically confirmed at $z_{\mathrm{spec}}=1.4541$ \citep{Nord_2016}. 

We model the system as two smooth NFW \citep[NFW;][]{Navarro_1997} halos in separate lens planes, using the multi-plane formalism \citep{Blandford_1986} as implemented in \texttt{lenstronomy} \citep{Birrer_2021}. Halo masses are taken from the DECam weak-lensing NFW fits of \citet{McCleary_2015}, with $M_{200\mathrm{c}}=1.1\times10^{15} \ \mathrm{M_{\odot}}$ for \abell\ and $1.03\times10^{15} \ \mathrm{M_{\odot}}$ for ACT-CL~J0330$-$5227, and concentrations from the $c(M)$ relation of \citet{Bhattacharya_2013} at each cluster's redshift. \abell\ is placed at its weak-lensing barycentre and ACT-CL~J0330$-$5227 at the position of its BCG \citep{Nord_2016}, $28\arcsec$ from the SZ centroid and $\sim7\farcm6$ north-east of \abell. We do not include individual cluster members or BCG components, as we focus on the extended, low-magnification regime rather than the detailed structure of the critical curves.

The magnification, $\mu$, is computed from the Hessian of the lensing potential via finite differences with a step of $10^{-3}$~arcsec, which we find minimises numerical errors. We evaluate $|\mu|$ in each pixel assuming a source redshift $z_{s}=8$, after finding variations of no more than $1\%$ between $6<z_{s}<12$. This assumption, and indeed lensing as a whole, has no effect on our photometric redshift estimates, as they are based solely on galaxy colours. To reduce the overall sensitivity of our EVS results, we mask any pixel with $|\mu|>1.5$, fill any holes to create a homogeneous region, and dilate it by $5\arcsec$. Outside of the masked region, we de-lens galaxy fluxes using the $|\mu|$ value at the centres reported by \texttt{Source Extractor}, and recover the effective source-plane area by normalising each pixel's nominal $0.003 \ \mathrm{arcsec}^{2}$ area by its $|\mu|$ value. 

\begin{figure}
    \centering
    \includegraphics[width=\columnwidth]{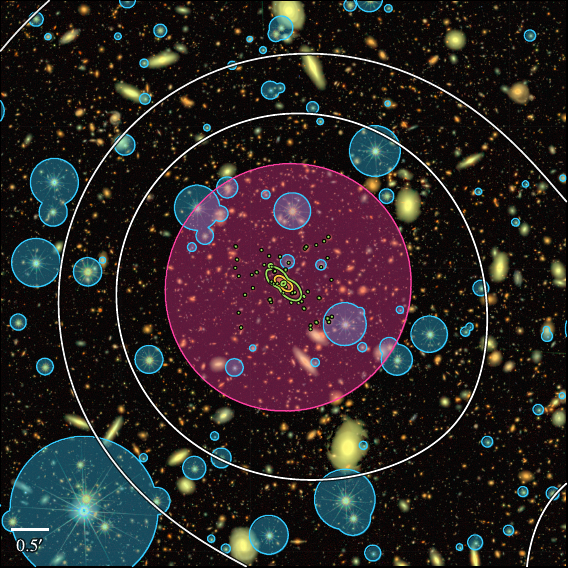}
    \caption{An $8' \times8'$ cutout of an RGB image centred on the ACT-CL~J0330$-$5227 galaxy cluster. The pink shaded region shows the excluded $|\mu|>1.5$ region, with white contours enclosing regions of factor 1.3, 1.2 and 1.1 magnification. The orange and green lines show the $z=1.4541$ and $z=10$ critical curves of \cite{Furtak_2026}. Blue shaded regions indicate masked stars.\vspace{0.5em}}
    \label{fig:cutout}
\end{figure}

We test the model in the core of ACT-CL~J0330$-$5227, the only region of the field with strong-lensing constraints. Although the model is not fitted to any lensed features, its tangential critical curve for the spectroscopically confirmed arc at $z_{\mathrm{s}}=1.4541$ has an effective Einstein radius of $\theta_{\mathrm{E}}=6\farcs8$, consistent with the $6\farcs1\pm1\farcs5$ of \citet{Nord_2016}. \citet{Furtak_2026} recently presented a strong-lensing model of this cluster from the same Roman commissioning data, constrained by 11 multiple images of three background galaxies. The projected mass within 200~kpc predicted by our model, $1.3\times10^{14}\ \mathrm{M_{\odot}}$, matches their result within $1\sigma$, but the Einstein radii of $9\farcs1$ at $z_{\mathrm{s}}=2$ and $14\farcs8$ at $z_{\mathrm{s}}=10$ exceed their $7\farcs6\pm0\farcs8$ and $12\arcsec\pm1\arcsec$ by $\sim20\%$. Our simple model therefore slightly overestimates the core's lensing strength, but this region, all 11 multiple images, and all cluster galaxies used by \citet{Furtak_2026} lie well within the masked region, as shown by the pink shaded region in Figure \ref{fig:cutout}.

\subsection{Masking}\label{data:masking}

In addition to masking strongly lensed regions, we construct masks to remove spurious sources. We mask any region within 50 pixels of an image edge, where dithering can increase noise. This includes all open edges and any enclosed gap larger than 1000 pixels. This limit ensures that small gaps and saturated pixels do not mask otherwise reliable data. Diffraction spikes are a more likely source of contamination, as deblending can split them into many small faint objects that can mimic high-redshift galaxies. Given the wide FOV of the \wfi, manually masking these spikes is not feasible. Instead, we mask stars, their bright halos, and their diffraction spikes simultaneously with large circular regions. While this causes some unnecessary loss of survey area around the largest stars, it makes masking scalable and reproducible. We place these at the position of any source in the \emph{Gaia} DR3 catalogue with a star classification probability of at least 0.5. We size these regions using the equation

\begin{equation}
    r_{\mathrm{mask}}(G) = r_{\mathrm{ref}}\, 10^{\,\alpha\,(G_{\mathrm{ref}} - G)} \, ,
    \label{eq:mask_radius}
\end{equation}
where $G$ is the \textit{Gaia} $G$-band magnitude. We determine the free parameters $r_{\mathrm{ref}} = 7\farcs0$ at
$G_{\mathrm{ref}} = 18$, and $\alpha = 0.14$, by visually inspecting skycells containing large stars. 

The edge, star and lensing masks are applied after cataloguing by removing any source whose central pixel falls within them. Masked regions are also omitted from the quoted survey area, which is $1524 \ \mathrm{arcmin}^{2}$ after requiring coverage in all filters, and $1450 \ \mathrm{arcmin}^{2}$ after accounting for lensing of the $z=8$ source plane.

\section{Identifying High-Redshift Galaxies}\label{sec:dropouts}

We create an initial sample of high-redshift galaxy candidates by requiring a non-detection ($<2\sigma$) in F062 and at least two $5\sigma$ detections in longer-wavelength filters. The Lyman breaks of galaxies at $z>5.5$ should lie entirely redward of the longest wavelength probed by F062, and they should lie entirely bluewards of F158 at $z\sim10$. While there may be some bias against fainter objects at higher redshifts, the bright galaxies of interest to EVS will still have significant flux in F158 and the very wide F146. In addition to these flux cuts, we require minimal flagging by \texttt{Source~Extractor} ($<8$) and that the FWHM it measures exceeds that of the F213 PSF. 

\subsection{Template Fitting}\label{dropouts:templates}

Photometric redshifts ($z_{\mathrm{phot}}$) are then estimated for the initial dropout sample using \eazy, following the approach of several high-redshift studies \citep[e.g.][]{Hainline_2024, Hainline_2026, Austin_2026}. We use the  \texttt{sfhz\_blue\_agn} template set, which includes 14 templates with different levels of dust attenuation and lognormal star formation histories which cannot exceed the age of the universe. A blue extreme emission line galaxy template is also included, based on the $z=8.9$ example identified by \citet{Carnall_2023}, alongside an AGN torus template. The blue colours of these templates are expected to be more representative of the young stellar populations existing at high-redshift, and have been shown to reduce the $\chi^{2}$ of fits in this regime \citep{Finkelstein_2022}. \citet{Austin_2026} also showed that this set performed best of four alternative template sets tested against spectroscopic redshifts.

As the throughput of each filter is detector-dependent\footnote{\href{https://science.nasa.gov/mission/roman-space-telescope/wfi-technical/}{science.nasa.gov/mission/roman-space-telescope/wfi-technical}}, we provide \eazy\ with transmission curves averaged over all 18. An additional 5\% systematic error is applied to each flux to account for potential zero-point offsets. We reduce potential systematic $z_{\mathrm{phot}}$ overestimation at $z>6$ by enabling the
damped \lya\ correction procedure based on the \citet{Asada_2025} $N_{\mathrm{HI}}$ column densities. Our fiducial ``free'' run, with allowed redshifts $0.01<z<20$, and a second ``low-z'' run limited to $z<6$, both assume a flat, magnitude-independent prior. 

Photometric searches for high-redshift galaxies with \jwst\ have revealed that brown dwarfs can mimic their colours over a limited number of broadband filters, including dropping out at short wavelengths. This can lead to significant contamination, which is particularly concerning for an EVS study, as these nearby objects can appear bright. We use a complementary template-fitting code, \bdfinder\footnote{\href{https://github.com/tHarvey303/BD-Finder}{github.com/tHarvey303/BD-Finder}}, to identify dropout candidates at high risk of being contaminants. The same filter transmission curves and $5\%$ systematic error as the \eazy\ fits are used. We fit L, T, and Y–type brown dwarf templates from the \texttt{sonora bobcat} \citep{Marley_2021}, \texttt{cholla} \citep{Karalidi_2021}, \texttt{diamondback} \citep{Morley_2024} and \texttt{LOWZ} \citep{Meisner_2021} libraries, and record the best $\chi^{2}$. An object is considered more likely to be a brown dwarf than a galaxy if $\chi_{\mathrm{BD}}^{2}<\chi^{2}_{\mathrm{free}}$, and it satisfies the compactness criterion $C/C_{\rm PSF}<1.1$. For consistency with \citet{Austin_2026}, we adopt $C=f_{32}/f_{16}$, where $f_{32}$ and $f_{16}$ are the fluxes in $0\farcs32$ and $0\farcs16$ apertures respectively, and $C_{\rm PSF}$ is the same quantity measured from the F158 PSF. This additional criterion allows us to retain clearly extended candidates with brown dwarf-like SEDs.

\subsection{Selection Criteria}\label{dropouts:criteria}

Using the full redshift probability distribution functions (PDFs) from both runs, we apply further cuts to retain redshifts that are well constrained and consistent with the photometry. Again largely following \citet{Austin_2026}, we require that 

\begin{enumerate}
    \item Every band entirely blueward of \lya\ has S/N~$<2$. In addition, we require
    \begin{equation*}
        \chi^{2}_{\rm blue} \equiv \sum_{i\,\in\,{\rm blue}}
        \mathrm{sgn}(f_i)\left(\frac{f_i}{\sigma_i}\right)^{2} < 3,
    \end{equation*}
    which rejects sources with marginal positive flux in several blueward bands \citep{Bouwens_2011, Oesch_2012}.
    \item All filters entirely redward of \lya\ should be $>2\sigma$ detected.
    \item At least two bands redward of \lya\ should be $>5\sigma$ detected. If F213 is the only band redward of the break, it should be detected at $>8\sigma$.
    \item The \eazy\ template combination should fit with $\chi^{2}_{\nu}<6.0$. 
    \item The ``free'' \eazy\ fit should also be better fitting than the ``low-z'' result at $>2\sigma$ significance.
    \item At least $60\%$ of the ``free'' redshift PDF must lie within $10\%$ of the best-fitting redshift, indicating a narrow peak. \begin{equation*}
        \int^{1.1\times z_{\rm best}}_{0.9\times z_{\rm best}} p(z)\ \mathrm{d}z>0.6.
    \end{equation*}
    \item The object is not classified as a brown dwarf.
\end{enumerate}

\begin{figure*}
    \centering
    \includegraphics[width=\textwidth]{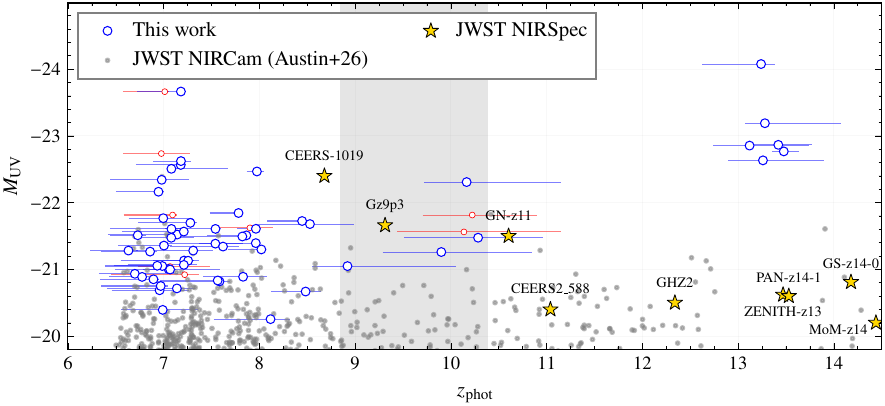}
    \caption{The redshifts and de-lensed rest-frame UV magnitudes of the galaxies in our high-redshift sample (blue), inferred from the \eazy\ best-fitting template combination. Galaxies that pass all seven selection criteria but are removed by visual inspection are shown in red. The grey shaded region indicates where the Lyman break falls between the F106 and F158 filters. Gold stars show spectroscopically confirmed galaxies from \citet{Bunker_2023,  Larson_2023, Boyett_2024, Castellano_2024, Carniani_2024, Harikane_2024, Akins_2026, Donnan_2026} and \citet{Naidu_2026}.}
    \label{fig:z_muv}
\end{figure*}

This yields a sample of 68 sources, which all co-authors then visually inspected to remove remaining interlopers. Five objects were found to be too extended, with the inferred redshift implying an unphysical size. Two were blended with a nearby galaxy, and another was likely contaminated by a bright neighbour. Two more were too compact to be distinguished from hot pixels. Our clean, final sample of 58 high-redshift galaxy candidates now has an ill-defined selection function, but this is not particularly limiting to EVS, assuming that the brightest objects are preserved.

\subsection{The High-Redshift Sample}\label{dropouts:sample}

Figure~\ref{fig:z_muv} shows the redshifts and implied rest-frame de-lensed UV magnitudes ($M_{\mathrm{UV}}$) of our high-redshift candidates. We estimate the latter by averaging the best-fit \eazy\ template combination over a [1450,1550]\AA\ window, with a median de-lensing factor of $4\%$. 

The bulk of candidates occupy two redshift clumps, one centred on $z_{\mathrm{phot}}\approx8$ containing 49 galaxies, the other on $z_{\mathrm{phot}}\approx13$ containing 6 galaxies, with three $z\sim10$ galaxies in between. Unsurprisingly, we do not consider this representative of the real Universe. Instead, it reflects our selection criteria and the filter set available in this field. Criterion 6 requires that the redshift be tightly constrained, and with these filters this is only possible when the Lyman break falls within F106 ($6.7\lesssim z \lesssim 8.9$) or F158 ($10.4 \lesssim z \lesssim 13.6$), where the partial suppression of that band's flux pins down the break wavelength. At $8.9 \lesssim z \lesssim 10.4$, the break lies between these two filters, so while F062 and F106 are fully suppressed, F158 and F213 are unaffected. In this scenario, the break position is constrained only by the F146 filter, which spans a broad $\sim$0.93--2.0\,$\mu$m wavelength range. Its flux changes only gradually with redshift, allowing large variations within the 5\% systematic uncertainty, and the resulting $p(z)$ distributions are too broad to satisfy criterion 6 in most cases. This is evident in the three surviving $z\sim10$ objects, which have the most uncertain redshifts. Furthermore, criterion 6 removes $\sim70\%$ of galaxies with best-fit redshifts in this regime, compared to $55\%$ below and $ 42\%$ above. This effect should be mitigated by including F129 and F184, as in planned deep surveys \citep{Roman_2025}.

The grey points in Figure \ref{fig:z_muv} show the positions of galaxies in this space identified by \jwst, taken from the $\sim700 \ \mathrm{arcmin}^{2}$ compilation of \citet{Austin_2026}. The $z<10.5$ galaxies naturally occupy the bright end of this distribution as they are identified from shallower imaging. The number density is generally consistent with expectations, given that the \abell\ field spans more than twice the area, but there may be an excess of $M_{\mathrm{UV}} <-22.5$ objects. 

\begin{figure*}
    \centering
    \includegraphics[width=\textwidth]{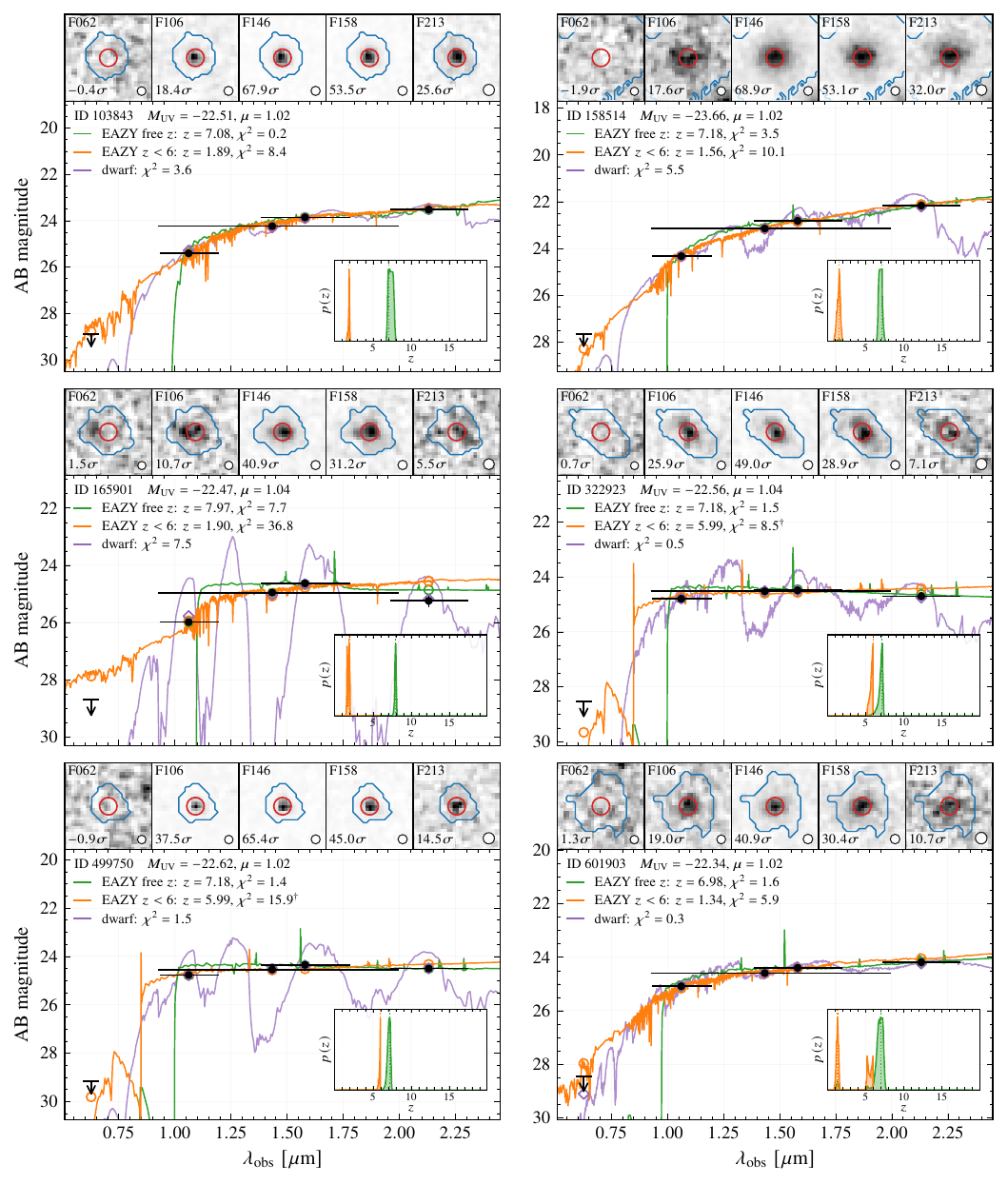}
    \caption{The six brightest $z_{\mathrm{phot}}<9.5$ galaxy candidates selected by this work. Each panel shows $1\farcs5\times 1\farcs5$ cutouts in all five filters and the corresponding SNRs, with a $0\farcs32$ aperture (red) and the segmentation region (blue) overlaid. The PSF FWHM is represented by a white circle. Below, black points show the SED, with horizontal bars indicating the width of each filter. The best-fitting ``free'', ``low-z'' and brown dwarf templates are shown in green, orange and purple respectively. The inset panel displays the $p(z)$ from both runs, each normalised by its maximum value. $^{\dagger}$\eazy\ did not refit the templates at the best-fit redshift because it lies at the edge of the redshift grid. The template coefficients were refitted at the grid redshift of lowest $\chi^2$, and the spectrum, $z$, $\chi^2$ and $M_\mathrm{UV}$ are derived from this fit.}
    \label{fig:z6_bright}
\end{figure*}

Figure \ref{fig:z6_bright} shows the cutouts, SEDs and \eazy\ fit results for the six most intrinsically UV-bright galaxies at $z<9.5$. All have well-constrained redshifts and very well-fitting templates with $\chi^{2}_{\nu}<2$. Four objects are clearly extended, confirming they are real galaxies, but 103843 and 499750 are somewhat compact and resemble the PSF. While they pass criterion 7, follow-up observations are needed to rule out proper motion and confirm that they are not brown dwarfs. Regardless of the nature of these two sources, \nroman\ is already easily detecting galaxies that rival the most luminous identified by \jwst. 

\begin{figure*}
    \centering
    \includegraphics[]{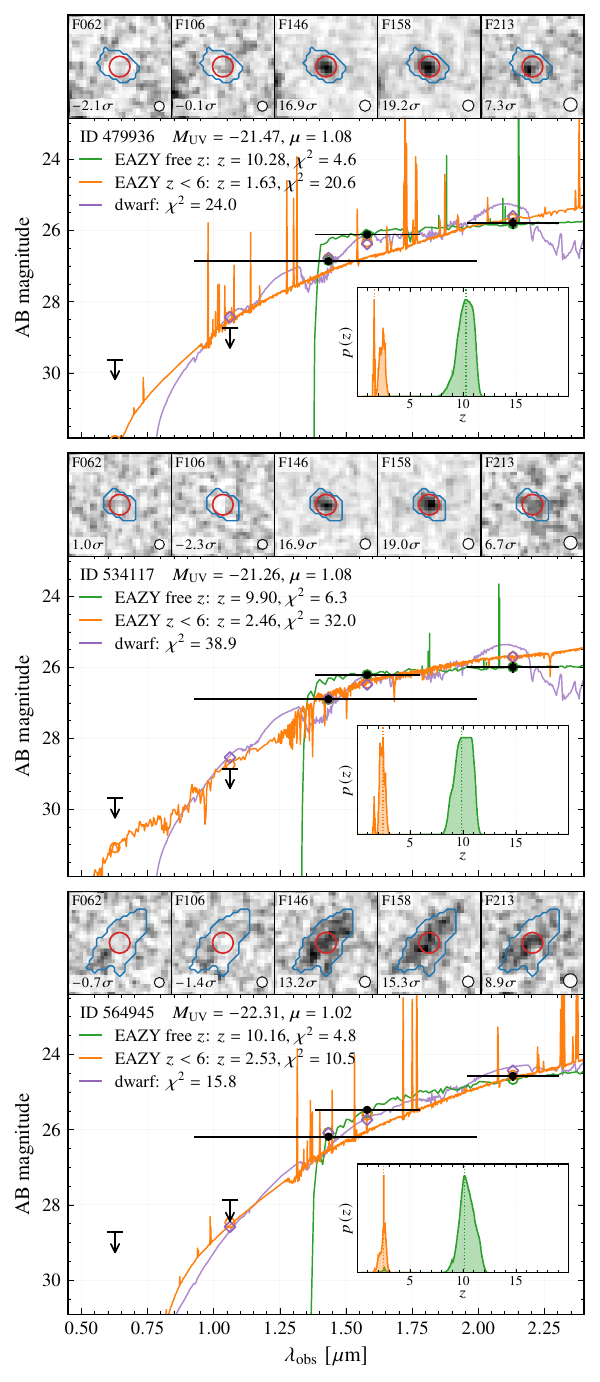}
    \caption{The three $z_{\mathrm{phot}}\sim10$ galaxy candidates selected by this work. The formatting and components are the same as Figure \ref{fig:z6_bright}.}
    \label{fig:z10_diagnostics}
\end{figure*}

A similar set of diagnostics for the three $z\sim10$ galaxies is shown in Figure \ref{fig:z10_diagnostics}. While the redshifts are more uncertain due to the limited filter coverage, these sources are clear dropouts and are well detected as extended sources in the three longer-wavelength filters. With $M_{\mathrm{UV}}=-22.31$, galaxy 564945 is one of the brightest galaxies identified at this epoch.

\begin{figure*}
    \centering
    \includegraphics[width=\textwidth]{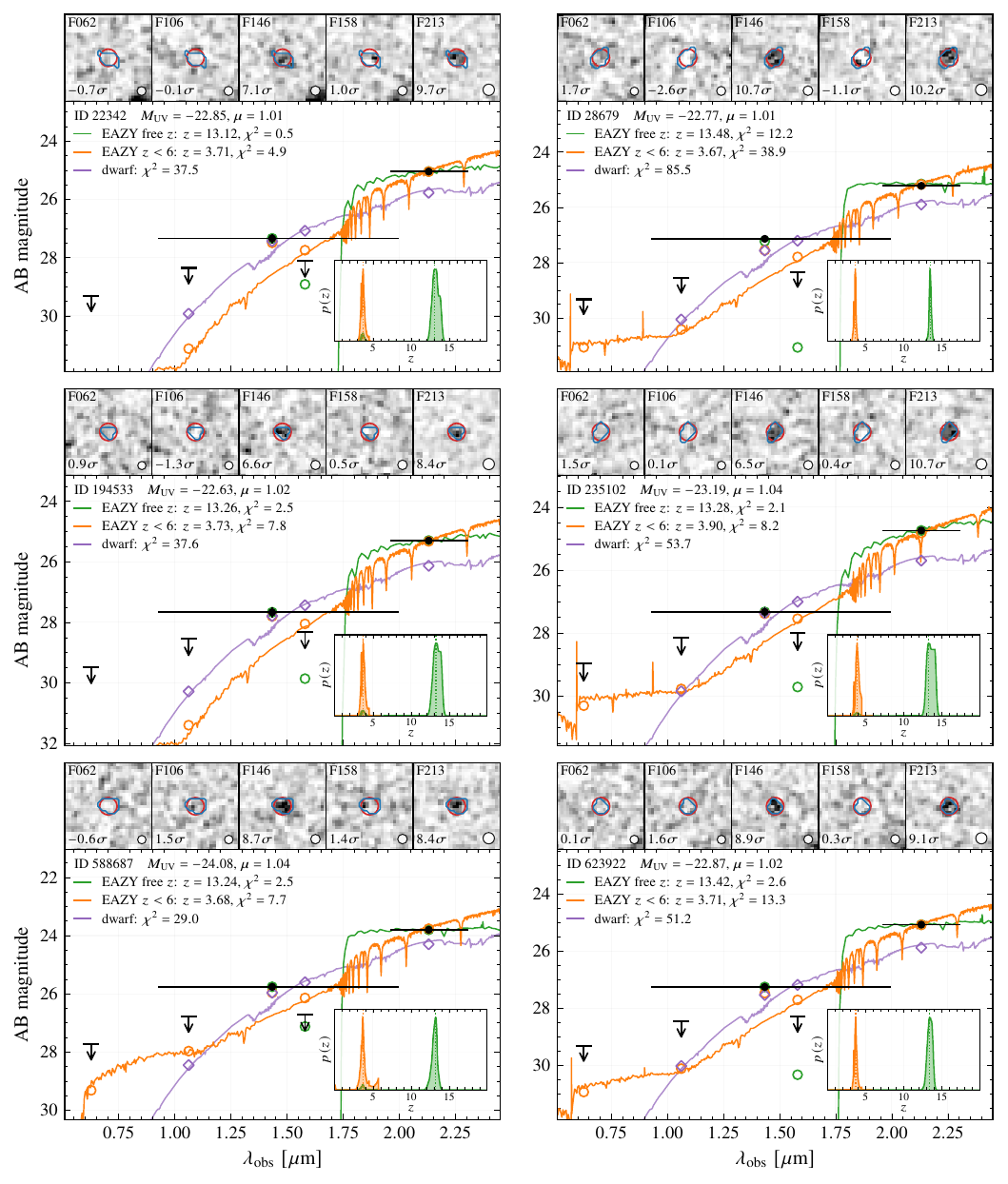}
    \caption{The $z_{\mathrm{phot}}\sim13$ galaxy candidates selected by this work. The formatting and components are the same as in Figure \ref{fig:z6_bright}.}
    \label{fig:z13_diagnostic}
\end{figure*}

Turning now to the $z>13$ clump in Figure \ref{fig:z_muv}, these galaxies are unsurprisingly inferred to be exceptionally bright to be detectable by \nroman. While all are at $M_{\mathrm{UV}}<-22.5$, one object, 588687, exceeds $M_{\mathrm{UV}}=-24$. A large population of such objects seems unlikely, given that \citet{Austin_2026} report none across $\sim700 \ \mathrm{arcmin}^{2}$ of \jwst\ imaging. Looking at the cutouts in Figure \ref{fig:z13_diagnostic}, these sources are very compact, but have very poorly fitting brown dwarf templates, and must be more extended than the F213 PSF to be included in the initial dropout sample. Galaxies at this redshift should only be detected in F213, and from residual red light in the very broad F146. This is true of our candidates, but this makes it difficult to distinguish them from noise fluctuations or smoothed hot pixels. While some fraction of these sources are very likely to be spurious, even one object being at such high-z has interesting implications for early galaxy formation (\S\ref{sec:evs}). Confirming whether they are real galaxies can be done relatively cheaply with further imaging to reduce noise and rule out proper motions. Following this, \jwst/NIRSpec follow-up can be used to confirm the inferred redshifts. The positions and properties of these candidates, as well as the aforementioned bright low-redshift galaxies, are listed in Table \ref{tab:candidates}.
\section{Extreme Value Statistics}\label{sec:evs}

In this section, we compare our dropout candidates against extreme value predictions for the brightest galaxy expected within the $1450 \ \mathrm{arcmin}^{2}$ science area of the \abell\ field. These predictions are built on the redshift-dependent halo mass function (HMF) and give the expected distribution of the maximum mass a galaxy can reach at a given redshift if it formed under the $\Lambda$CDM cosmology and an assumed star formation efficiency $f_{\star}$. A galaxy exceeding the $f_\star=1$ limit, where every baryon in its halo has formed stars, would be in tension with the cosmological model.

Traditionally, these comparisons require estimates of galaxy stellar masses, which can be inferred using SED fitting. However, the reliability of such inference techniques when applied to only five broad filters is unclear, particularly when two may be entirely undetected. SED fitting can also be plagued by biases from outshining and AGN contamination, which limit constraining power. \citet{Lovell_2026} explored an alternative approach in which forward modelling is used to predict the brightness of the extreme galaxies, which can then be compared directly to real galaxies in the observer frame. This requires a series of assumptions about the nature of the stellar populations, specifically when they formed, how enriched they are, and their intrinsic spectra. \citet{Lovell_2026} investigated the impact of these assumptions, finding that while different parametric SFHs can introduce variations of $\sim1 \ \mathrm{dex}$ at the highest redshifts, the assumed stellar population synthesis (SPS) model, initial mass function (IMF) and metallicity contribute $\lesssim0.3 \ \mathrm{dex}$. \citet{Lovell_2026} also found that while the majority of galaxies identified by \jwst\ are consistent with the EVS prediction, some photometric $z\sim25$ candidates exceed it with $4\sigma$ significance.

\begin{figure*}
    \centering
    \includegraphics[width=\textwidth]{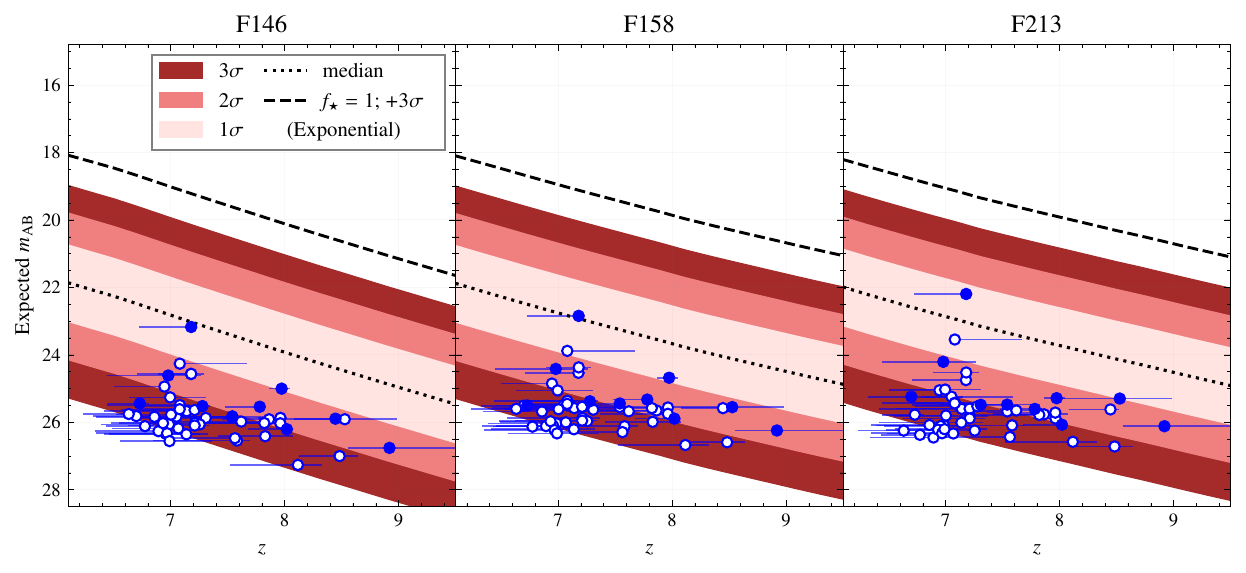}
    \caption{The extreme value prediction for the brightest galaxy in the $1450 \ \mathrm{arcmin}^{2}$ \abell\ survey area considered in this work, restricted to $6<z<9.5$. The brightest galaxy in each occupied $\Delta z=0.2$ shell is denoted by a filled circle. The dotted line shows the median prediction assuming an exponential SFH, with the shaded bands indicating the confidence limits. The dashed line shows the upper $3\sigma$ confidence limit when $f_{\star}=1$. The left, centre and right panels show the prediction and observed galaxy fluxes in F146, F158 and F213 respectively.}
    \label{fig:exp_z6}
\end{figure*}

\begin{figure*}
    \centering
    \includegraphics[width=\textwidth]{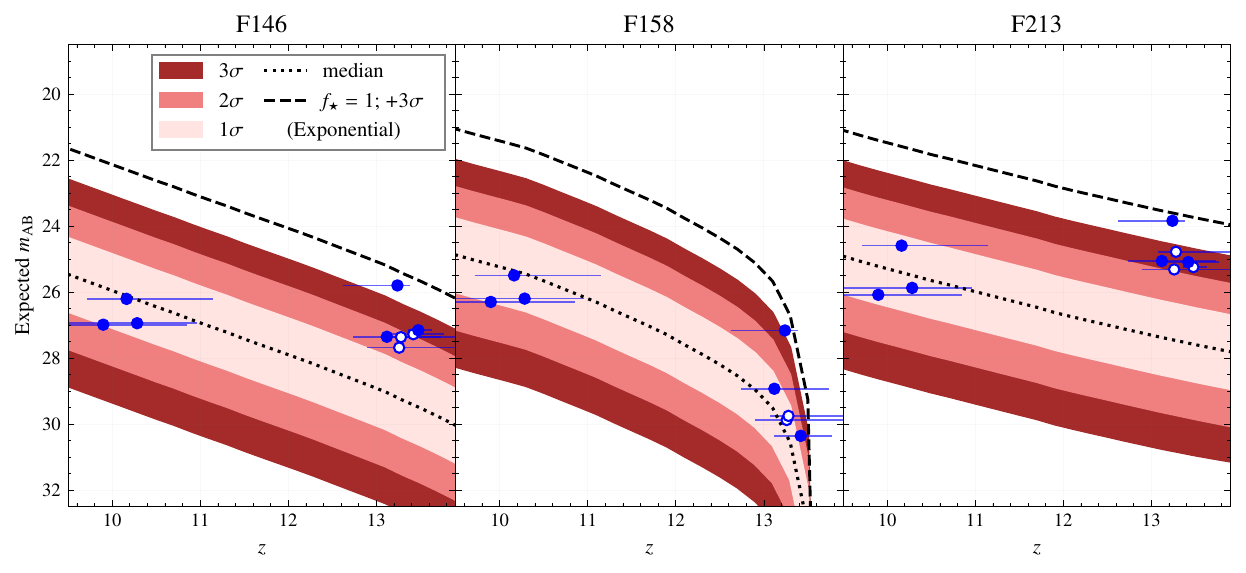}
    \caption{The same as Figure \ref{fig:exp_z6}, but restricted to a redshift range $9.5<z<14$.\vspace{0.5em}}
    \label{fig:exp_z10}
\end{figure*}

We use the \texttt{evstats}\footnote{\href{https://github.com/christopherlovell/evstats}{github.com/christopherlovell/evstats}} package to make observer-frame EVS predictions for the $1450 \ \mathrm{arcmin}^{2}$ source plane area at $z=8$ considered in this work. We adopt the \citet{Yung_2024} HMF based on the \textsc{gureft} N-body simulations \citep{Yung_2024b}, and use a \texttt{CAMB} \citep{Lewis_2000} transfer function with \citet{Eisenstein_1998} extrapolation. We adopt the same flat $\Lambda$CDM cosmology as \textsc{gureft}, with $h=0.678$, $\Omega_{m,0}=0.307$ and $\Omega_{b,0}=0.0486$. To construct the galaxies within these halos, we assume a lognormal distribution $\ln(f_{\star}) \sim N(-2,1)$, such that the median is $f_{\star} \sim 0.14$. Predictions are made in redshift shells of $\Delta z=0.2$, and are per shell, rather than cumulative. See \cite{Lovell_2026} for further details of the \texttt{evstats} approach.

Our fiducial forward model is the same as that of \citet{Lovell_2026}, which is based on an exponentially increasing SFH with e-folding timescale $\tau=100 \ \mathrm{Myr}$ and fixed metallicity $Z=0.01$. Intrinsic stellar emission is provided by the \texttt{BPASS-v2.2.1} \citep{Stanway_2018} SPS models, which include binary systems and the young stellar populations expected to be ubiquitous at high redshift. The grid we use assumes a \citet{Chabrier_2003} IMF with $M_{\mathrm{min}}=0.1 \ \mathrm{M_{\odot}}$ and $M_{\mathrm{max}}=300 \ \mathrm{M_{\odot}}$, and includes nebular emission from \texttt{Cloudy-v23.01} \citep{Gunasekera_2025}. We do not include dust attenuation, so our predictions are an upper bound on the expected flux. Attenuation by the IGM follows the \cite{Madau_1996} prescription. The \texttt{evstats} package uses \synthesizer\ \citep{Lovell_2025_syn, Roper_2025} to perform this forward modelling.

We predict the flux of the brightest galaxy in F146, F158 and F213, which should all capture a significant fraction of the light redward of the Lyman break at all but the highest redshifts. Given the two distinct redshift populations identified in Section \ref{dropouts:sample}, we perform our EVS analysis separately for $z<9.5$ and $z>9.5$ samples. We note that we do not implement the work of \citet{Jespersen_2025}, which incorporates cosmic variance into the EVS framework. Given the wide area used in this paper, we expect cosmic variance to have a negligible impact on the EVS flux contours compared to forward modelling assumptions. 

\begin{figure*}
    \centering
    \includegraphics[width=\textwidth]{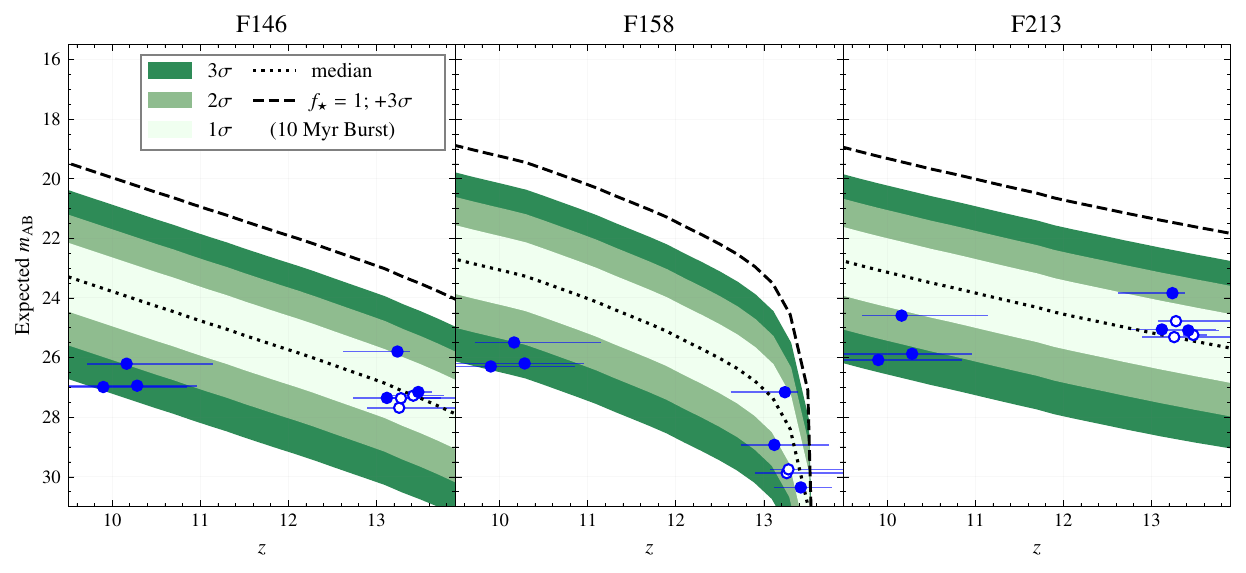}
    \caption{The same as Figure \ref{fig:exp_z6} but restricted to a redshift range $9.5<z<14$ and using a $10 \ \mathrm{Myr}$ burst SFH to construct the EVS prediction. The green shaded bands show the confidence limits of this model.}
    \label{fig:burst_z10}
\end{figure*}

\begin{figure*}
    \centering
    \includegraphics[width=\textwidth]{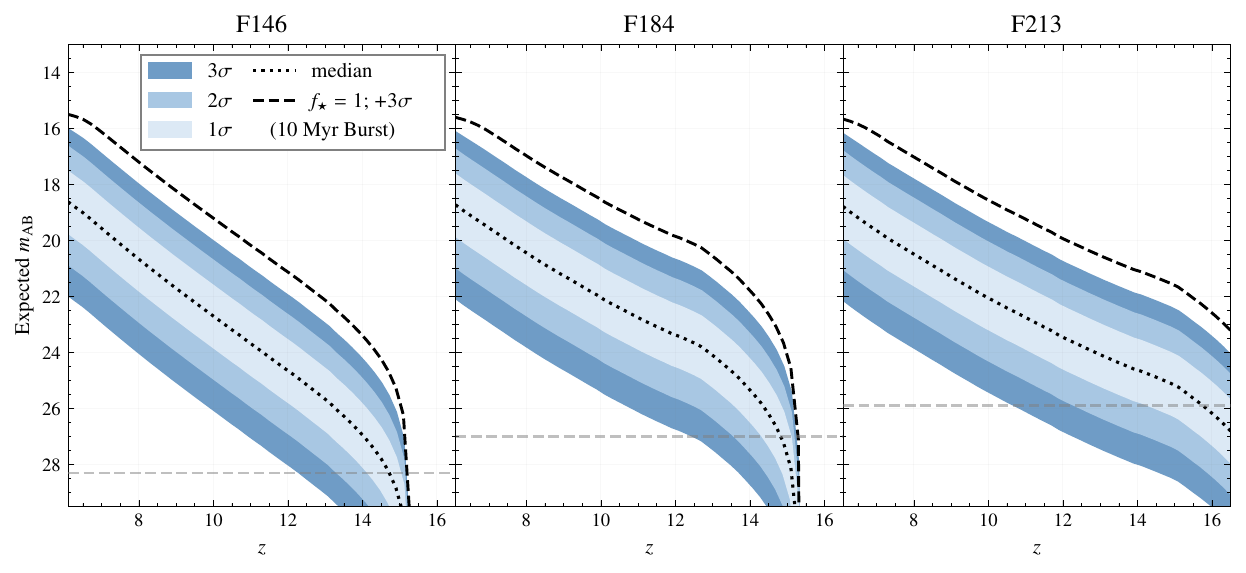}
    \caption{The brightest galaxies expected in the \nroman\ \hlwas\ deep tier F146, F184 and F213 filters under a bursty star formation scenario. This assumes a survey area of $19.2 \ \mathrm{deg}^{2}$ and the predicted $5\sigma$ depths are indicated by dashed grey horizontal lines.}
    \label{fig:evs_hlwas}
\end{figure*}

Figure \ref{fig:exp_z6} compares the lower-redshift candidates to the EVS prediction over that redshift range. The contours are broad, with the $3\sigma$ limits spanning six magnitudes. Interestingly, many galaxies fall systematically below the median line, with the difference exceeding $3\sigma$ in some cases. This is to be expected, as only one galaxy in each $\Delta z=0.2$ shell can be the brightest, so all others should be somewhat below. We can therefore conclude that our $z<10$ galaxies are consistent with $\Lambda$CDM, and even the bright $M_{\mathrm{UV}}\sim-24$ objects are expected. In fact, with only two of the brightest shell galaxies falling within $1\sigma$ of the median line in each filter, the EVS model suggests that the most luminous galaxies may be missing from our catalogue. This seems unlikely given that they should be the easiest to detect. It is more likely that their redshifts are underestimated, or that the omission of dust from our modelling becomes significant at these redshifts. Regardless, these results motivate future work exploring the completeness of high-redshift \nroman\ samples.

The $z\sim10$ and $z\sim13$ candidates are overlaid on the same EVS prediction in Figure \ref{fig:exp_z10}. The contours span a similar $6 \ \mathrm{mag}$ range in this regime, only decreasing significantly in F158 at $z>13$ as the Lyman break moves through it. For this reason, the EVS predictions are not particularly useful in this filter, as the galaxy fluxes become more sensitive to noise. Looking instead at F213, the three $z\sim10$ galaxies each occupy their own $\Delta z=0.2$ redshift shell, and are each consistent with the EVS prediction with probability to exceed $\mathrm{PTE} \equiv p(m_{\mathrm{max}}<m_{\mathrm{obs}})= 0.63, 0.78$ and $0.25$ for 479936, 534117 and 564945 respectively. These galaxies do not exceed the EVS prediction even when considering the redshift uncertainties.

The galaxies at $z\sim13$ are in stark contrast to the other galaxy candidates and the EVS prediction. Both the F146 and F213 fluxes of 588687 are in $>3\sigma$ tension, with the latter approaching the $3\sigma$ limit of $f_{\star}=1$. The other candidates are in either $>1$ or $>2\sigma$ tension in both filters. In addition to 588687, 22342 and 623922 are the brightest objects in their redshift shells and have $\mathrm{PTE}=6\times 10^{-5}, 0.01$ and 0.005 respectively, demonstrating significant tension with the EVS model. Redshift uncertainties cannot reconcile these galaxies, so taken at face value, they suggest that baryons may be converted into stars more efficiently than previously thought. Alternatively, with 588687 approaching the $f_{\star}=1$ limit, it may be in tension with the formation of massive halos predicted by $\Lambda \mathrm{CDM}$.

However, before questioning the cosmological model, we should question whether the forward model is representative of galaxies expected at this redshift. \jwst\ studies have found that many galaxies in the early universe may undergo bursty star formation \citep{Sun_2023, Gelli_2024, Bregou2026, Munoz2026}. This temporarily inflates their luminosities relative to galaxies of the same mass forming more steadily, as bright young stars contribute a larger fraction of this mass. Our forward model does not account for this, instead assuming that all galaxies follow a steady exponential increase. \citet{Lovell_2026} found that strong galaxy-to-galaxy burstiness can increase the predicted NIRCam fluxes by up to $1 \ \mathrm{mag}$. Rather than introducing stochasticity, we explore the impact of bursty star formation by replacing our fiducial exponential SFH with a constant SFH with a maximum age of $10 \ \mathrm{Myr}$. This represents a very intense burst and ensures that all bright massive stars, with typical lifetimes of $\sim 10 \ \mathrm{Myr}$, contribute to the observed magnitude. While such intense bursts are unlikely to be representative of all galaxies in a redshift shell, they may be responsible for the brightest galaxies that EVS tests.

Figure \ref{fig:burst_z10} shows the position of the same $9.5<z<14$ galaxies on the bursty EVS contours. While the range of expected magnitudes is unchanged, the median has increased by $\sim 2 \ \mathrm{mag}$. This means that, like the $z<9.5$ galaxies, the $z\sim10$ clump now falls systematically below the median prediction. The $z\sim13$ clump is now largely consistent with the median, with 588687, 22342 and 623922 having $\mathrm{PTE}=0.08, 0.44$ and 0.037. The former can be brought into $1\sigma$ agreement when considering the 16th percentile of its $p(z)$. Given these results, we do not consider the existence of $m_{\mathrm{AB}}\sim24.5$ galaxies at $z\sim13$ to be in tension with $\Lambda\mathrm{CDM}$, and they are in fact expected in a bursty star formation scenario.

The deep tier of \nroman's High-Latitude Wide-Area Survey \citep[\hlwas;][]{Roman_2025} will provide an opportunity to study the early universe across an even wider area of $\sim 19.2\ \mathrm{deg}^{2}$. Imaging in seven filters from F087 to F213 will enable a similar dropout selection, but with superior depth and more reliable photometric redshifts. Figure \ref{fig:evs_hlwas} shows the extreme value prediction for F146, F184 and F213 in such a field, again within a bursty star formation scenario. F158 is available to the deep tier, but F184 probes further redward of the Lyman break, so will more readily detect high-redshift galaxies. The dashed horizontal lines show the predicted $5\sigma$ depths of the survey, which intersect with the median prediction at $z\sim15$. We can therefore expect the survey to identify at least one $z\sim15$ galaxy, with $m_{\mathrm{AB}}\sim26$ in F213 and potentially remaining detectable in F146 and F184. The \nroman\ eXtreme Deep Field \citep[\rxdf;][]{Yan_2026} will go deeper still, albeit over only $<700 \ \mathrm{arcmin}^{2}$. A bursty EVS model predicts that the \rxdf\ will observe at least one $z\sim16.5$ galaxy, with $m_{\mathrm{AB}}\sim28$ in F213. However, it will be entirely undetected in all other \nroman\ bands, reducing the chance of measuring a reliable photometric redshift, if it is included in a catalogue at all.
\section{Conclusions}\label{sec:conclusion}

We have presented a first glimpse of \nroman's potential to identify luminous galaxies in the early universe, leveraging \wfi\ ``first-look'' commissioning observations. We focus on the \abell\ field, which includes deep imaging in F062 (28.3 mag), intermediate-depth imaging in F106, F146, and F158 ($\sim27.5 \ \mathrm{mag}$), and shallow coverage in F213 (25.9 mag), all covering a common $\sim1450 \ \mathrm{arcmin}^{2}$ area. We apply thorough background subtraction, PSF homogenisation and masking routines to make this data science-ready. We find that the PSFs predicted by \texttt{stpsf} are $10-15\%$ more centrally concentrated than empirical measurements, due to additional extended light. We construct simple NFW profile-based magnification maps and find they are consistent with observed lensed features around ACT-CL J0330-5227. 

We then employ \eazy\ template fitting to estimate the redshifts of F062 dropout candidates identified by \texttt{Source Extractor}. We perform visual inspection and apply a series of cuts to minimise contamination from spurious sources, brown dwarfs and low-redshift interlopers. This reveals 49 robust galaxy candidates at $6<z<9.5$, and a further 3 at $z\sim10$. Several of the low-redshift objects are exceptionally bright $(M_{\mathrm{UV}}<-22.5)$, while one object, 158514, reaching $M_{\mathrm{UV}}=-23.66$. This demonstrates \nroman's unique ability to identify statistical samples of luminous galaxies in the epoch of reionisation and constrain the bright end of the luminosity function with high significance.

We also find six luminous F158 dropouts at $z\sim13$, a significant excess relative to \jwst\ samples. These galaxies are naturally compact and well-detected in only two filters, increasing the risk of contamination. However, only one of these galaxies needs to be real to have interesting implications for early galaxy formation and \nroman's science return, which is not implausible. For this reason, we provide the positions of these candidates, along with the $z\sim10$ and bright $z\sim7$ objects in Table \ref{tab:candidates}, with a view to spectroscopic follow-up to confirm their existence and redshifts. 

We use the \texttt{evstats} extreme value statistics package to determine whether the luminosities of these galaxies are in tension with $\Lambda\mathrm{CDM}$. The $z<9.5$ objects consistently fall below the EVS prediction, suggesting that even the most luminous candidates are expected within such a survey under $\Lambda\mathrm{CDM}$. All three $z\sim10$ candidates fall within the expected $1\sigma$ contours, while all $z\sim13$ candidates are in $>2\sigma$ tension in F213. The brightest candidate 588687 even approaches the $f_{\star}=1$ limit. While these objects may be in tension with $\Lambda\mathrm{CDM}$, we show that bursty star formation can naturally explain all six in this survey volume. The results are consistent with \jwst\ findings that bursty star formation drives the most luminous galaxies identified at cosmic dawn. We use EVS to make predictions for the brightest galaxies that will be observed by the \hlwas\ deep tier and the \rxdf, finding that their respective depths and areas will be sufficient to detect the brightest bursty galaxy at $z\sim15$ ($m_{\mathrm{AB}}\sim26$) and $z\sim16.5$ ($m_{\mathrm{AB}}\sim28$) respectively. However, the latter will only be detected in a single filter, making confident detection and accurate photometric redshift estimates challenging.

\section*{Acknowledgements}

This work is based on observations made with the NASA Nancy Grace \nroman\ Space Telescope. \nroman\ is supported by NASA's Science Mission Directorate. The data were obtained from the Mikulski Archive for Space Telescopes at the Space Telescope Science Institute, which is operated by the Association of Universities for Research in Astronomy, Inc., under NASA contract NAS5-26555 for \nroman.  These observations are associated with the Commissioning Program 1061.

We acknowledge support from the ERC Advanced Investigator Grant EPOCHS (788113).

We also wish to acknowledge the following open-source software packages used in the analysis: \texttt{Astropy} \citep{Astropy_2022}, \texttt{CMasher} \citep{van-der-Velden_2020}, \texttt{h5py}, \texttt{Matplotlib} \citep{Hunter_2007}, \texttt{Numpy} \citep{Harris_2020} and \texttt{Scipy} \citep{Virtanen_2020}.

We list here the roles and contributions of the authors according to the Contributor Roles Taxonomy (CRediT)\footnote{\href{https://credit.niso.org/}{credit.niso.org}}.
\textbf{JCT}: Conceptualisation, Data curation, Methodology, Investigation, Formal Analysis, Visualisation, Writing - original draft. \textbf{DA, CJC}: Conceptualisation, Methodology, Investigation, Writing - original draft. \textbf{JCJDS, CJEG, LQ}: Investigation, Writing - review \& editing.

\section*{Data Availability}

The L3 \nroman\ imaging products are publicly available on MAST, alongside the L1 and L2 products they are constructed from, and all other \nroman\ survey data. The catalogues and EVS predictions produced as part of this work will be made publicly available upon acceptance of the manuscript, as will the analysis code.


\newpage
\bibliographystyle{mnras}
\bibliography{roman, austind} 

\onecolumngrid
\begin{appendix}

\section{Details of Interesting Candidates}\label{sec:candidates}

Table \ref{tab:candidates} gives the properties of the most intriguing candidates identified in this work. It is divided into a bright, low-redshift sample, a $z\sim10$ sample, and a $z\sim13$ sample. We hope these details enable spectroscopic follow-up to confirm the photometric redshifts.

\begin{table*}
\centering
\renewcommand{\arraystretch}{1}
\begin{tabular}{lccccccccc}
\toprule
ID & RA & Dec & F062 & F106 & F146 & F158 & F213 & $z_{\rm phot}$ & $M_{\rm UV}$ \\
 & (deg) & (deg) & (nJy) & (nJy) & (nJy) & (nJy) & (nJy) &  & (AB) \\
\midrule
\multicolumn{10}{c}{$z_{\rm phot} < 9.5, \  M_{\mathrm{UV}}<-22$} \\
\midrule
103843 & 52.88067 & -52.84756 & $-2.0\pm4.9$ & $244.6\pm13.3$ & $716.9\pm10.6$ & $1016.4\pm19.0$ & $1386.8\pm54.1$ & $7.08^{+0.59}_{-0.04}$ & $-22.51$ \\
158514 & 52.88945 & -52.81941 & $-28.9\pm15.4$ & $657.4\pm37.4$ & $1952.4\pm28.3$ & $2642.6\pm49.8$ & $4805.1\pm150.1$ & $7.18^{+0.00}_{-0.45}$ & $-23.66$ \\
165901 & 53.00477 & -52.59533 & $8.7\pm5.8$ & $140.3\pm13.1$ & $362.3\pm8.9$ & $488.0\pm15.7$ & $279.2\pm50.9$ & $7.97^{+0.08}_{-0.11}$ & $-22.47$ \\
322923 & 52.94196 & -52.63907 & $4.7\pm6.7$ & $419.7\pm16.2$ & $540.1\pm11.0$ & $558.1\pm19.3$ & $457.6\pm64.3$ & $7.18^{+0.05}_{-0.47}$ & $-22.56$ \\
499750 & 52.55114 & -52.14508 & $-3.4\pm3.9$ & $441.1\pm11.8$ & $542.4\pm8.3$ & $647.8\pm14.4$ & $563.2\pm38.8$ & $7.18^{+0.11}_{-0.29}$ & $-22.62$ \\
601903 & 52.19489 & -52.84547 & $9.4\pm7.3$ & $329.3\pm17.4$ & $518.8\pm12.7$ & $621.1\pm20.4$ & $754.0\pm70.6$ & $6.98^{+0.29}_{-0.54}$ & $-22.34$ \\
\midrule
\multicolumn{10}{c}{$z_{\rm phot} \sim 10$} \\
\midrule
479936 & 52.51443 & -52.38929 & $-5.0\pm2.4$ & $-0.4\pm5.3$ & $60.6\pm3.6$ & $120.5\pm6.3$ & $162.5\pm22.3$ & $10.28^{+0.67}_{-0.78}$ & $-21.47$ \\
534117 & 52.38556 & -52.47583 & $2.3\pm2.2$ & $-10.9\pm4.8$ & $58.2\pm3.4$ & $109.8\pm5.8$ & $134.1\pm20.0$ & $9.90^{+0.95}_{-0.61}$ & $-21.26$ \\
564945 & 52.27902 & -52.91832 & $-3.9\pm5.9$ & $-18.3\pm12.6$ & $119.6\pm9.1$ & $230.5\pm15.0$ & $528.7\pm59.1$ & $10.16^{+0.99}_{-0.45}$ & $-22.31$ \\
\midrule
\multicolumn{10}{c}{$z_{\rm phot} \sim 13$} \\
\midrule
22342 & 52.95329 & -53.04122 & $-2.5\pm3.4$ & $-0.8\pm8.2$ & $41.6\pm5.8$ & $9.7\pm10.1$ & $344.2\pm35.4$ & $13.12^{+0.62}_{-0.38}$ & $-22.85$ \\
28679 & 52.33234 & -52.97585 & $5.8\pm3.3$ & $-17.8\pm6.8$ & $49.9\pm4.7$ & $-8.7\pm8.2$ & $290.4\pm28.4$ & $13.48^{+0.16}_{-0.12}$ & $-22.77$ \\
194533 & 53.02212 & -52.18028 & $2.6\pm2.9$ & $-9.0\pm6.8$ & $30.7\pm4.6$ & $4.1\pm8.4$ & $272.2\pm32.4$ & $13.26^{+0.64}_{-0.36}$ & $-22.63$ \\
235102 & 52.91907 & -52.70940 & $6.6\pm4.5$ & $1.3\pm9.7$ & $41.1\pm6.3$ & $4.6\pm11.1$ & $445.2\pm41.5$ & $13.28^{+0.79}_{-0.21}$ & $-23.19$ \\
588687 & 52.39966 & -52.30575 & $-8.1\pm14.2$ & $51.0\pm34.1$ & $174.1\pm20.1$ & $49.6\pm35.9$ & $1057.6\pm125.9$ & $13.24^{+0.14}_{-0.62}$ & $-24.08$ \\
623922 & 52.61279 & -52.16282 & $0.4\pm3.4$ & $11.8\pm7.3$ & $44.6\pm5.0$ & $2.6\pm8.6$ & $334.1\pm36.9$ & $13.42^{+0.35}_{-0.31}$ & $-22.87$ \\
\bottomrule
\end{tabular}
\caption{Properties of the most noteworthy high-redshift candidates identified in the \abell\ field. Total fluxes are in $\mathrm{nJy}$ before de-lensing, to enable lens-model-agnostic comparisons to other catalogues. $z_{\rm phot}$ is the best-fitting \eazy\ redshift with 16th and 84th percentiles of $p(z)$.}
\label{tab:candidates}
\end{table*}

\end{appendix}

\end{document}